\documentclass[aps,pre,reprint,superscriptaddress,amsmath,amssymb]{revtex4-2}

\usepackage{graphicx}
\usepackage{dcolumn}
\usepackage{bm}
\usepackage{hyperref}
\usepackage{booktabs}
\usepackage{float}

\begin{document}

\title{Effective Dimension of Natural Language Representations}

\author{Fatemeh Lalegani}
\affiliation{Department of Physics and Astronomy, University of Waterloo, Waterloo, Ontario, N2L 3G1, Canada}

\author{Robert Mann}
\affiliation{Department of Physics and Astronomy, University of Waterloo, Waterloo, Ontario, N2L 3G1, Canada}
\affiliation{Perimeter Institute for Theoretical Physics, Waterloo, Ontario, N2L 2Y5, Canada}

\author{Eric De Giuli}
\affiliation{Department of Physics, Toronto Metropolitan University, M5B 2K3, Toronto, Canada}

%\date{\today}

\begin{abstract}
Word embeddings represent the rich structure of human language in high-dimensional vector spaces, although not all dimensions may contribute independent information. Here, we develop an embedding-based probabilistic context-free grammar (PCFG), inspired by the random language model (RLM), to identify the effective dimension of word-embedding spaces. We first validate the approach on synthetic data with a planted effective dimension and show that the model recovers the imposed dimensional structure with good accuracy. We then apply the framework to GloVe embeddings, using their geometry to construct the latent and surface components of the grammar. Inspired by the observables used in the RLM to characterize its phase transition, we examine how these observables change with increasing embedding dimension and identify the onset of their saturation. We define this saturation scale as an effective dimension, beyond which additional dimensions produce only limited changes. Our approach connects the geometry of word embeddings with the statistical structure of a generative grammar and provides a means of distinguishing informative dimensions from additional dimensions that contribute little new information.
\end{abstract}

\maketitle

\section{Introduction}

High-dimensional vector spaces provide a natural setting for representing the complex relationships among words. Word embeddings exploit this idea by representing lexical items as continuous vectors whose geometric relationships encode aspects of linguistic structure. These representations have played an important role in a broad range of natural language processing (NLP) tasks, including information retrieval, document classification, question answering, named entity recognition, sentiment analysis, and parsing \cite{manning2008introduction,sebastiani2002machine,tellex2003quantitative,turian2010word,lample2016neural,socher2013recursive,socher2013parsing}.

The structure of word embeddings can be characterized through geometric relationships such as distances, angular similarities, and vector differences \cite{mikolov2013linguistic}. Word representations have been learned using approaches ranging from global methods such as latent semantic analysis \cite{deerwester1990indexing} to local context-based models such as skip-gram \cite{mikolov2013linguistic}. The GloVe (Global Vectors) word-embedding model combines global word--word co-occurrence statistics with a log-bilinear regression framework to produce word representations with meaningful vector-space structure \cite{pennington2014glove}.

The dimensionality of word vectors can substantially influence their ability to capture linguistic structure, as well as their computational cost. Low-dimensional embeddings may not provide sufficient capacity to capture the range of semantic and syntactic relationships present in the data, whereas excessively high-dimensional embeddings may contain redundant information and incur greater computational cost. This issue has become increasingly relevant as representation-based approaches have evolved from static word embeddings to modern neural language models, in which high-dimensional token representations are processed across multiple layers. 

Several approaches have addressed this dimensionality question from different perspectives. Yin and Shen \cite{yin2018dimensionality} identified a bias--variance trade-off that gives rise to an optimal embedding dimensionality, while Nalisnick and Ravi \cite{nalisnick2015learning} proposed learning data-dependent embedding dimensions. For skip-gram embeddings, a lower bound on the required dimensionality based on pairwise equidistant words was derived in Ref.~\cite{patel2017lower}. Word embeddings have also been shown to be highly anisotropic, with much of their energy concentrated along a small number of dominant directions \cite{mu2018all}. More recent studies have investigated low-dimensional representation manifolds in neural networks \cite{ansuini2019intrinsic}, dimensionality reduction and intrinsic dimensionality in text embeddings \cite{tsukagoshi2025redundancy}, and direct estimation of the intrinsic dimension of token-embedding manifolds \cite{kataiwa2025measuring}.

Here, we ask how the statistical behavior of a language model changes as progressively more dimensions of the embedding space become accessible. To address this question, we use an embedding-based probabilistic context-free grammar (PCFG) inspired by the RLM \cite{degiuli2019random}, and treat the embedding dimension as a control parameter. A key reason for using the random language
model (RLM) is that it displays a phase transition between two different types of language generation. In the disordered regime, generated sentences are largely random and lack any clear structure. However, in the organized regime, more complex statistical patterns and long-range correlations begin to appear. This transition can be studied by examining changes in the model's entropy and order parameters \cite{degiuli2019random}. The presence of these two regimes makes the RLM a useful model for studying how structure develops in language and how it changes as the model moves between different states.

It is important to distinguish the present framework from the original RLM. In the original model, the grammatical weights are drawn from a statistical ensemble, and the phase transition between disordered and organized regimes arises from these random grammars. In contrast, the grammatical weights in our construction are not randomly drawn from an ensemble; they are determined by the geometric relationships between the embedding vectors. We therefore construct an embedding-based PCFG and use observables inspired by the RLM to characterize how its statistical properties evolve as the accessible embedding dimension increases. In particular, we investigate the transition from dimension-dependent behavior to saturation of these observables, which allows us to identify an effective dimension of word embeddings.

The geometry of the embedding vectors is incorporated into the construction of the latent and surface components of the grammar, allowing the resulting model observables to reflect changes in the accessible embedding space. We examine how these observables change with increasing dimension and identify the dimension beyond which they approach saturation. We define the onset of this saturation as an effective dimensional scale, beyond which additional dimensions produce little further change in the measured properties of the model. To test whether this procedure can identify a known dimensional structure, we first consider a synthetic dataset with a planted effective dimension, in which a prescribed number of dimensions are statistically independent while the remaining dimensions depend on them. We find that the proposed framework successfully recovers the planted effective dimension. We then apply the same procedure to GloVe word embeddings, where the underlying dimensional scale is not known a priori, to estimate their effective dimension. Our approach therefore characterizes effective dimension through the response and eventual saturation of the model observables, including entropy and order parameters, as the accessible embedding dimension is increased.

\section{Model Description}

The RLM, introduced in Ref. \cite{degiuli2019random}, is a minimal model of language structure that can capture long-range dependencies through a stochastic context-free grammar. Recently, the RLM was used to model the dependence of entropy on context length  \cite{giorlandino2026phase,degiuli2026scaling}. The RLM uses fixed grammatical weights drawn from a statistical ensemble. Here, we develop an embedding-based PCFG inspired by the RLM. Unlike the original RLM, in which grammatical weights are drawn from a statistical ensemble, our branching and emission probabilities are constructed from the geometric relationships between vector embeddings. This construction allows the grammar to inherit structure from the embeddings themselves. In this way, the grammar represents a minimal framework to generate structured text, which still allows long-range dependencies. It is also consistent with recent linguistic work that attempts to locate language-specific structure in the lexicon rather than the grammatical rules that combine words.

In the model, sentences are generated through rules describing the branching of latent symbols and the emission of observable words. The grammar is specified by a rank-2 matrix $O$, associated with word emissions, and a rank-3 $M$, associated with the branching of latent symbols. Specifically, $O_{ia}$ corresponds to the emission rule $i\rightarrow a$, while $M_{ijk}$ corresponds to the branching rule $i\rightarrow jk$, where $i,j,k$ denote latent states and $a$ denotes an observable word.

Following the sampling procedure of Ref.~\cite{degiuli2019random}, sentences are sampled according to the probabilities specified by $M$ and $O$. In our vector formulation, each latent state and observable word is associated with an embedding vector, which is used to construct the corresponding branching and emission probabilities. For each grammar realization, a fixed number $n$ of sentences is generated. Sentence generation begins from the root of the CFG, which serves as the start symbol. The grammar is then expanded recursively: at each step, a latent state is either replaced by an observable word with probability $p$, according to the emission probabilities $O$, or expanded into two latent states with probability $1-p$, according to the branching probabilities $M$. The parameter $p$ therefore controls the balance between termination and branching and, consequently, the typical size of the generated sentences. Following Ref.~\cite{degiuli2019random}, we set $p=1/2+\epsilon$, with $\epsilon>0$ small, to generate large but finite trees. This procedure continues until no latent states remain. The resulting sequence of observable words constitutes the sampled sentence, while the latent states, represented by their corresponding embedding vectors, define the underlying latent structure of the derivation.

\subsection{Observables}

In the original RLM, the transition between the disordered and organized regimes can be observed through changes in several model observables. The latent and surface entropies describe the information content of the hidden and observable sequences, respectively. In addition, the latent and surface order parameters measure how much the emission probabilities differ from a uniform distribution. These four observables provide different ways of examining the statistical structure of the generated language. In this paper, we use them to study how the structure of language generated by our embedding-based RLM changes as the embedding dimension increases. This allows us to examine how increasing the embedding dimensions affects the structure of the generated sequences. 

The statistical structure of the sampled sentences is characterized using the Shannon block entropy~\cite{shannon1948mathematical,degiuli2019random}. For a block of length $B$ in the observable sequence, the surface entropy is defined as
\begin{equation}
E_S(G;B)
=
-\frac{1}{B}
\sum_{\mathbf{w}\in\mathcal{W}^{B}}
P_G(\mathbf{w})
\log P_G(\mathbf{w}),
\label{eq:ES}
\end{equation}
where $\mathcal{W}^{B}$ is the set of possible sequences of $B$ observable words, $\mathbf{w}=(w_1,\ldots,w_B)$ denotes one such sequence, and $P_G(\mathbf{w})$ is its probability for a given grammar $G$. Similarly, the latent entropy is
\begin{equation}
E_L(G;B)
=
-\frac{1}{B}
\sum_{\mathbf{z}\in\mathcal{Z}^{B}}
P_G(\mathbf{z})
\log P_G(\mathbf{z}),
\label{eq:EL}
\end{equation}
where $\mathcal{Z}^{B}$ denotes the set of possible sequences of $B$ latent states, $\mathbf{z}=(z_1,\ldots,z_B)$ denotes one such sequence, and $P_G(\mathbf{z})$ is its probability for the grammar $G$. The factor $1/B$ gives the entropy per element of a block of length $B$. In the numerical calculations, these block entropies are estimated using the Grassberger method \cite{schurmann1996entropy,grassberger2003entropy}.

The order parameters quantify deviations from equal usage of the possible branching and emission rules in the generated derivations. Following Ref.~\cite{degiuli2019random}, we write the latent order parameter as
\begin{equation}
\mathcal{O}_L
=
\overline{\sum_{i,j,k}\mathcal{O}_{ijk}^{\,2}},
\label{eq:OL}
\end{equation}
where
\begin{equation}
\mathcal{O}_{ijk}
=
\left\langle
\delta_{z_{\alpha_1},i}
\left(
H^2
\delta_{z_{\alpha_2},j}
\delta_{z_{\alpha_3},k}
-1
\right)
\right\rangle .
\label{eq:Oijk}
\end{equation}
Here, $H$ is the number of latent vectors, $z_{\alpha_1}$ denotes the state at a parent vector, and $z_{\alpha_2}$ and $z_{\alpha_3}$ denote the states at its two child vectors. The indices $i,j,k=1,\ldots,H$ label the latent states, each of which is associated with an embedding-derived vector in our construction. The brackets $\langle\cdot\rangle$ denote an average over all interior vertices $\alpha$ and over derivations generated by a given grammar, while the overline denotes an average over grammar realizations. Thus, $\mathcal{O}_L$ quantifies the degree of nonuniformity in the occurrence of latent branching rules.

Similarly, following Ref.~\cite{lalegani2024robustness}, the surface order parameter is defined as
\begin{equation}
\mathcal{O}_S
=
\overline{\sum_{i,a}\mathcal{O}_{ia}^{\,2}},
\label{eq:OS}
\end{equation}
where
\begin{equation}
\mathcal{O}_{ia}
=
\left\langle
\delta_{z_{\nu},i}
\left(
W\delta_{w_{\nu},a}
-1
\right)
\right\rangle .
\label{eq:Oia}
\end{equation}
Here, $W$ is the vocabulary size, $i=1,\ldots,H$, and $a=1,\ldots,W$ labels an observable word embedding. The index $\nu$ denotes a surface vertex, $z_{\nu}$ is the latent state at that vertex, and $w_{\nu}$ is the corresponding observable word. The brackets $\langle\cdot\rangle$ denote an average over all surface vertices $\nu$ and over derivations generated by a given grammar, while the overline denotes an average over grammar realizations. Thus, $\mathcal{O}_S$ quantifies the degree of nonuniformity in the emission of observable words from latent states.

\subsection{Vector Embeddings}

In our approach, the embedding dimension is used as the control parameter. At each embedding dimensionality, the word embeddings are projected onto the corresponding lower-dimensional subspace, and the geometry of the projected vectors is used to construct the latent vectors and, subsequently, the branching and emission probabilities $M$ and $O$. Therefore, each latent state and observable word is associated with a continuous-valued vector representation, whose geometry is used to determine the grammar probabilities. This construction allows us to study how the model observables respond to changes in the dimensionality of the embedding space. We vary the accessible embedding dimension from one dimension up to the full dimensionality of the original representation and examine the resulting behavior of the model observables.

A common approach to dimensionality reduction is principal component analysis (PCA). PCA projects the data onto directions determined by the data itself, selecting first the direction of maximum variance and then successive orthogonal directions that capture the largest remaining variance. Although PCA is effective at preserving directions of largest variance, these directions do not necessarily contain the most linguistically relevant information. In Ref.~\cite{mu2018all}, word embeddings were shown to be highly anisotropic, with a substantial fraction of their variance concentrated along a small number of dominant directions even after subtracting the mean vector. Importantly, removing several of these dominant principal components was found to improve performance on word similarity, concept categorization, and word-analogy tasks, indicating that directions of largest variance are not necessarily the most informative for capturing linguistic structure.

\begin{figure}[t]
    \centering
    \includegraphics[width=1.05\columnwidth]{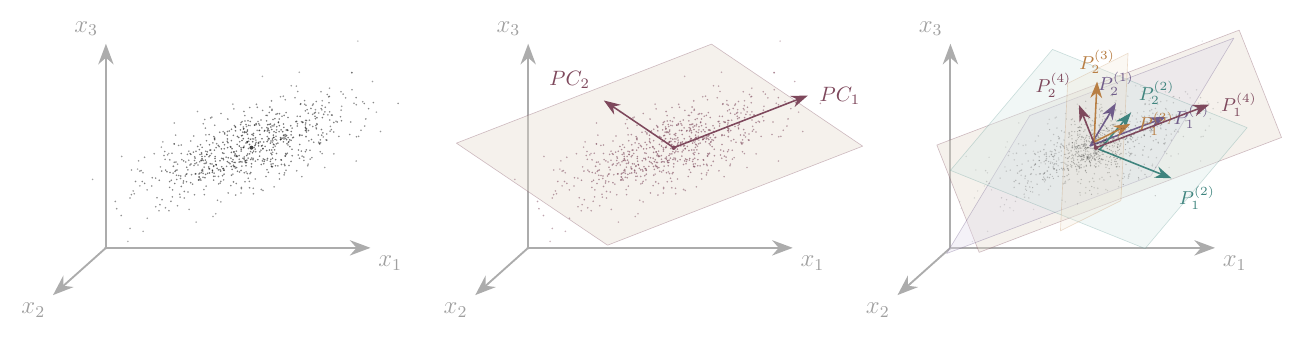}
    \caption{Schematic illustration of dimensionality reduction using PCA and random projection. The left panel shows the data in the original three-dimensional space. The middle panel illustrates PCA, where the projection directions are determined by the variance structure of the data. The right panel illustrates random projection (RP), where the projection directions are selected independently of the data distribution. Points are coloured differently for visual clarity, and do not distinguish different points in any way.}
    \label{fig:pca_rp}
\end{figure}

Here, we use random projection (RP), in which the projection directions are selected independently of the variance structure of the data, rather than prioritized by variance as in PCA. This allows us to examine the dimensional dependence of the model observables without imposing a variance-based ordering on the embedding space (Fig.~\ref{fig:pca_rp}).

\begin{figure}[!t]
    \centering

    \includegraphics[
        width=1\columnwidth
    ]{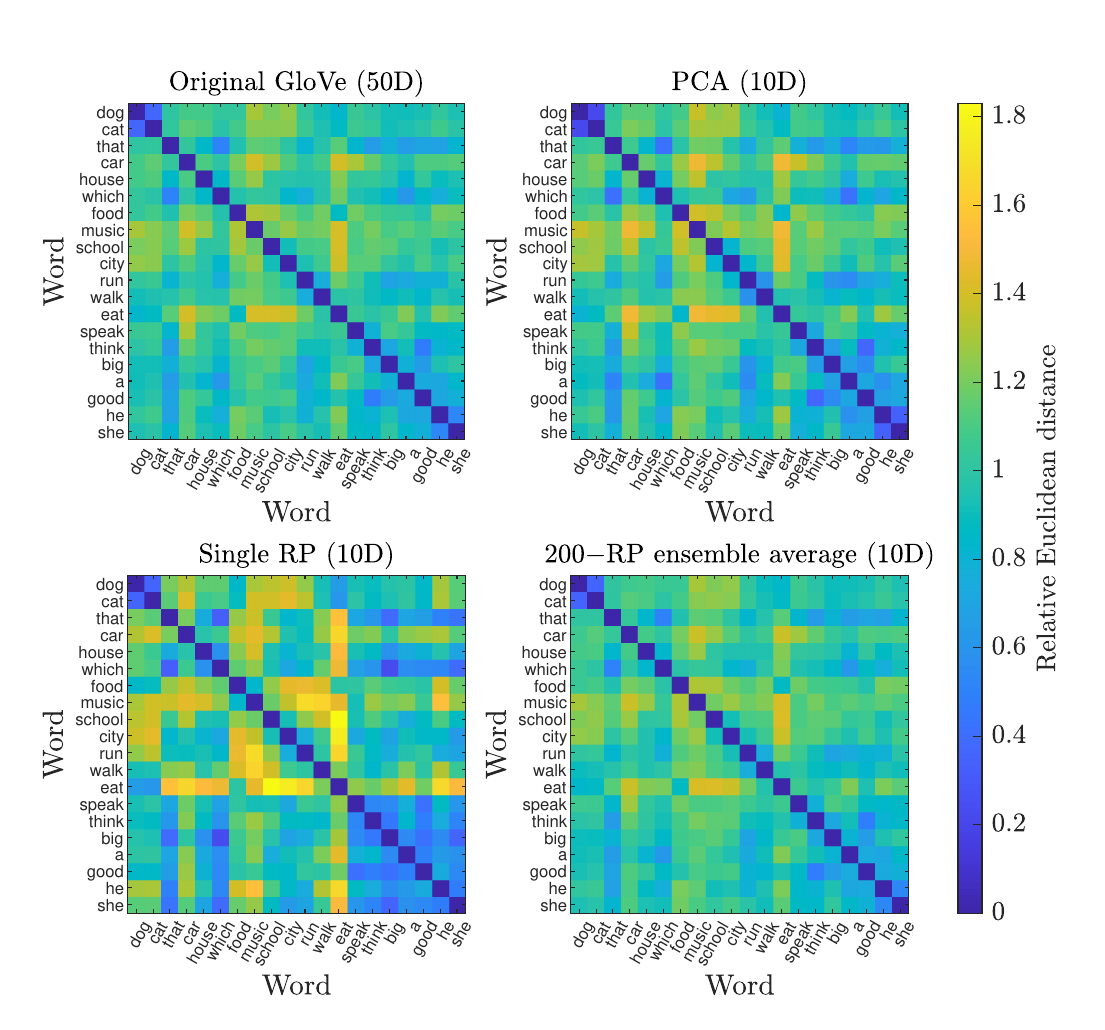}

    \vspace{-0.15cm}

    \caption{Pairwise relative Euclidean-distance heatmaps for GloVe word embeddings before and after dimensionality reduction. The upper-left panel shows the original 50-dimensional GloVe embeddings, and the upper-right panel shows their reduction to 10 dimensions using PCA. The lower-left panel shows a single random projection (RP) to 10 dimensions, while the lower-right panel shows the 200-RP ensemble average.}

    \label{fig:two_plots}
\end{figure}

To visualize how dimensionality reduction affects the relative geometric structure of the embedding space, we extract 20 word vectors from the 50-dimensional GloVe embeddings and reduce their dimensionality to 10. We compare the pairwise Euclidean-distance matrices of these vectors before and after dimensionality reduction using PCA and RP, as shown in Fig.~\ref{fig:two_plots}. While a single RP realization exhibits noticeable variation in the pairwise-distance structure, the ensemble average over independent random projections closely reproduces the relative distance pattern of the original embedding space.

Each element of a heatmap represents the Euclidean distance between a pair of word vectors, with the same set and ordering of words used in all panels. To remove differences in the overall distance scale and focus on the relative pairwise structure, each distance matrix is normalized by its mean pairwise distance. This normalization is applied only to the distance matrices used for visualization and does not modify or normalize the embedding vectors themselves.

To quantify how well the relative geometric relationships of the original embedding space are preserved after dimensionality reduction, we use the Pearson correlation coefficient. Pearson correlation measures the strength of the linear relationship between two sets of corresponding observations. Given two vectors $\mathbf{x}=(x_1,\ldots,x_n)$ and $\mathbf{y}=(y_1,\ldots,y_n)$, it is defined as
\begin{equation}
r=
\frac{\sum_{i=1}^{n}(x_i-\bar{x})(y_i-\bar{y})}
{\sqrt{\sum_{i=1}^{n}(x_i-\bar{x})^2}\sqrt{\sum_{i=1}^{n}(y_i-\bar{y})^2}},
\end{equation}
where $\bar{x}$ and $\bar{y}$ denote the mean values of $\mathbf{x}$ and $\mathbf{y}$, respectively. In our setting, $\mathbf{x}$ contains the pairwise quantities computed from the original GloVe embeddings, while $\mathbf{y}$ contains the corresponding quantities after dimensionality reduction. For the Euclidean-distance analysis, these quantities are the pairwise distances $d_{ij}$ and $\hat{d}_{ij}$ in the original and reduced-dimensional spaces, respectively. For the dot-product analysis, they are $\mathbf{v}_i^{T}\mathbf{v}_j$ and $\hat{\mathbf{v}}_i^{T}\hat{\mathbf{v}}_j$, where $\mathbf{v}_i$ and $\hat{\mathbf{v}}_i$ denote the $i$th word vector before and after dimensionality reduction, respectively. Pearson correlation therefore measures the preservation of the relative pattern of pairwise relationships rather than equality of their absolute numerical values. A value of \(r\) close to \(1\) indicates that pairs with larger or smaller values relative to other pairs in the original space tend to exhibit correspondingly larger or smaller values in the reduced-dimensional space.

\begin{figure}[!t]
    \centering
    \includegraphics[
        width=0.9\columnwidth
    ]{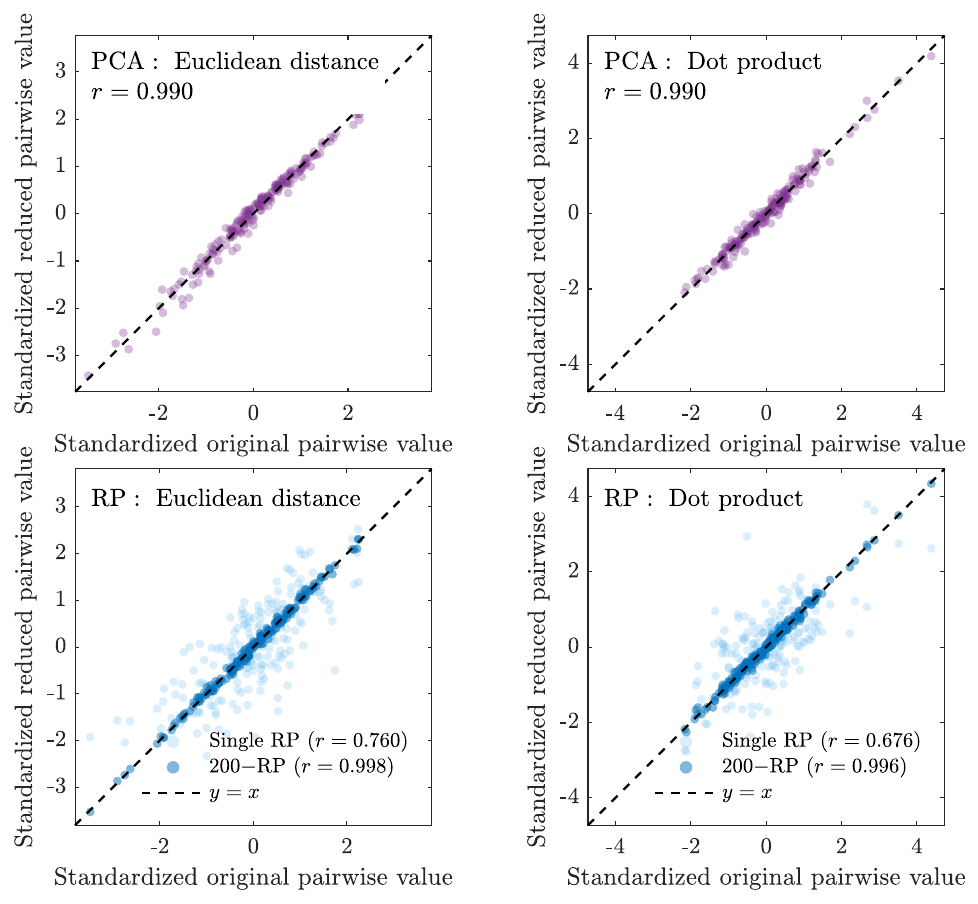}

    \caption{Comparison of the relative pairwise geometry preserved by PCA and RP after dimensionality reduction from 50 to 10 dimensions. The upper panels show the PCA results for pairwise Euclidean distances and dot products, while the lower panels show the corresponding results for the ensemble average over 200 independent RPs for both pairwise Euclidean distances and dot products. The light blue points represent single RP, while the dark blue points represent 200-RP.}
    \label{fig:pearsons}
\end{figure}

The Pearson coefficients are computed directly from the pairwise quantities described above. For visualization in Fig.~\ref{fig:pearsons}, the pairwise quantities for each representation are additionally standardized to zero mean and unit variance,
\begin{equation}
z_i=\frac{x_i-\bar{x}}{s_x},
\end{equation}
where \(s_x\) is the standard deviation of the corresponding set of pairwise quantities. This standardization is applied only to the pairwise quantities and does not modify or rescale the GloVe, PCA, or RP embedding vectors. Furthermore, because Pearson correlation is invariant under additive shifts and positive uniform rescaling, this visualization step does not change the reported correlation coefficients. The identity line in each panel therefore provides a visual reference for comparing the relative pairwise patterns after removing differences in overall offset and scale.

Figure~\ref{fig:pearsons} compares PCA, a single random projection, and the ensemble average over 200 independent random projections for dimensionality reduction from 50 to 10 dimensions. For consistency with the dimensionality-reduction procedure used throughout our analysis, the random projections are applied without dimension-dependent rescaling. This choice does not affect the Pearson correlations considered here, which are invariant under positive uniform rescaling. PCA yields Pearson correlations of \(r=0.990\) for both the pairwise Euclidean distances and dot products. For a single RP realization, the corresponding correlations are \(r=0.760\) and \(r=0.676\), respectively, reflecting the variability associated with an individual random projection. In contrast, averaging over 200 independent RPs increases the correlations to \(r=0.998\) for Euclidean distances and \(r=0.996\) for dot products. Thus, although a single RP preserves the relative pairwise structure less closely than PCA, the ensemble average substantially reduces projection-specific variability and closely reproduces the relative pairwise structure of the original embedding space.

Beyond this geometric preservation, unlike PCA, RP does not prioritize directions according to their variance. In our work, we have employed RP in the analysis because it allows the dependence of the RLM observables on embedding dimensionality to be examined without imposing a variance-based ordering on the embedding directions.

Following dimensionality reduction, the projected word embeddings are centered before constructing the latent states. Specifically, we compute the mean vector across all projected word embeddings and subtract it from each projected embedding. Using these centered embeddings, we then construct the latent states as described below. We subsequently examine how the model observables evolve as additional dimensions of the embedding space are incorporated.

\subsection{Grammar Construction}
First, we incorporate the embedding vectors into the CFG by constructing vector representations for the latent states of the grammar. The vocabulary is divided into grammatical categories, such as nouns, verbs, adjectives, and adverbs. For each category, we compute the centroid of the projected word vectors belonging to that category. The centroid provides a natural representative vector for the category; for example, averaging the vectors of the nouns yields a prototype that captures their shared embedding characteristics and can therefore be associated with the latent state representing the noun category. These category centroids serve as the initial latent vectors, or seeds, from which the remaining latent vectors are generated. Thus, for example, when ten grammatical categories are considered, the construction begins with ten latent-vector seeds.

The procedure used to generate additional latent vectors is motivated by the notion of Merge in Chomsky's Minimalist Program \cite{chomsky1995minimalist}. Merge is a binary structure-building operation that combines two existing syntactic objects to form a new syntactic object. In its simplest set-theoretic form, two objects $A$ and $B$ are combined as

\begin{equation}
\mathrm{Merge}(A,B)=\{A,B\}.
\end{equation}

The resulting object can itself participate in a subsequent Merge operation; for example,

\begin{equation}
\mathrm{Merge}(\{A,B\},C)=\{\{A,B\},C\}.
\end{equation}

Repeated application of this binary operation therefore generates increasingly complex hierarchical structures.

This recursive binary structure is related to the hierarchical organization of the CFG, where a latent state branches into two latent states through rules of the form $i\rightarrow jk$. While Merge and CFG branching represent different formal operations, they share the recursive binary structure that gives rise to hierarchical organization. This common structure motivates our recursive construction of latent states in the embedding space.

We fix the number of latent states to $H$ and associate each state with a vector in the continuous embedding space, thereby introducing a geometry among the latent states analogous to that of the word embeddings.

Motivated by this recursive binary construction, we generate the latent vectors starting from the category centroids as the initial latent-vector seeds and repeatedly combining pairs of existing vectors. At each step, two distinct latent vectors are selected randomly from the set of vectors generated up to that point. In our vector-space implementation, the combination of two latent vectors $\mathbf{h}_j$ and $\mathbf{h}_k$ is represented by vector addition,
\begin{equation}
\mathbf{h}_{\mathrm{new}}=\mathbf{h}_j+\mathbf{h}_k.
\label{eq:h}
\end{equation}
A newly generated vector is accepted only if its Euclidean distance from every previously generated latent vector exceeds a numerical tolerance of $10^{-10}$. Once accepted, it is added to the set of available latent vectors and can participate in subsequent combinations. This procedure is repeated until the required number $H$ of latent states is obtained. The random sequence of pair selections is generated using a fixed random seed to ensure reproducibility. 

We next use the geometric relationships among the latent vectors and the given word-embedding vectors to determine the grammar weights $M$ and $O$.

There are several choices of compatibility function for constructing these weights. In our framework, we choose a function that provides numerically stable behavior while allowing geometric properties of the latent representations, such as their relative orientation and magnitude, to jointly contribute to the resulting compatibility. Since the internal vectors are constructed through vector addition, we therefore require a function for $M$ to measure the relation between this composed child representation, $\mathbf{h}_j$ and $\mathbf{h}_k$ , and the parent vector $\mathbf{h}_i$. We define this compatibility using the dot product,
\begin{equation}
S(i,j,k)
=
\mathbf{h}_i^{\top}
\left(\mathbf{h}_j+\mathbf{h}_k\right) = \|\mathbf{h}_i\| \|\mathbf{h}_j+\mathbf{h}_k\|\cos\theta_{i,jk}.
\label{eq:E}
\end{equation}
The compatibility score $S$ is then transformed into a branching probability by exponentiating the score and normalizing over all allowed candidate child pairs. Thus, the elements of $M$ are defined as
\begin{equation}
M_{ijk}
=
\frac{
\exp\!\left[\beta S(i,j,k)\right]
}{
\displaystyle
\sum_{(j',k')\in\mathcal{A}_i}
\exp\!\left[\beta S(i,j',k')\right]
}.
\label{eq:M}
\end{equation}
where $\mathcal{A}_i$ denotes the set of allowed child pairs for parent state $i$, and $\beta$ controls how strongly differences in the compatibility score affect the branching probabilities. For each parent state $i$, the maximum value of $\beta S(i,j,k)$ over all allowed child pairs is subtracted from the corresponding scores before exponentiation. Since the same constant is subtracted from all scores associated with a fixed parent state, this shift leaves the normalized branching probabilities unchanged, while preventing numerical overflow when exponentiating large compatibility scores. For a fixed parent $i$ and $\beta>0$, candidate child pairs with larger compatibility scores $S(i,j,k)$ receive larger branching probabilities $M_{ijk}$. Since the compatibility score depends on both the relative orientation and magnitude of the latent vectors, these geometric contributions jointly determine the relative probability assigned to each branching rule. As will be shown in the following section, this choice of compatibility function allows the model to effectively recover the planted effective dimension of our synthetic dataset.

Since the composition \(\mathbf{h}_j+\mathbf{h}_k\) is invariant under interchange of the two child vectors, the compatibility score alone does not distinguish between the branching rules \(i\rightarrow jk\) and \(i\rightarrow kj\). To avoid counting both permutations of the same child pair, we impose an ordering based on the vector norms: the child with the smaller norm is assigned to the second index and the child with the larger norm to the third. Thus, for each unordered pair \(\{j,k\}\), only one of \(M_{ijk}\) or \(M_{ikj}\) is assigned a nonzero probability. We verified that removing this ordering and explicitly considering both permutations, \(i\rightarrow jk\) and \(i\rightarrow kj\), does not appreciably change the resulting model observables.

An alternative construction of $M$ can be based on the Euclidean distance between the parent vector and the composed representation of a candidate child pair. In this case, the compatibility score may be defined as the negative squared Euclidean distance. For a fixed parent $i$, $\|\mathbf{h}_i\|^2$ is constant across candidate child pairs and can therefore be omitted, giving
\begin{equation}
S^{Euc}(i,j,k) \equiv2\mathbf{h}_i^{\top}(\mathbf{h}_j+\mathbf{h}_k)-\|\mathbf{h}_j+\mathbf{h}_k\|^2.
\end{equation}

Therefore, the Euclidean score introduces an additional penalty on the norm of the composed child representation. However, there is no assumption in our model that candidate productions involving composed latent representations with larger norms should be intrinsically less probable, and thus this additional norm-dependent penalty has no direct probabilistic interpretation within the model. Although the dot-product score also depends on the magnitude of the composed child representation, it does not introduce a separate penalty on its norm. Instead, the magnitude contributes through its interaction with the parent representation, together with their relative orientation. Consistent with this distinction, the Euclidean-based construction does not recover the planted dimensional structure of the synthetic data as clearly as the dot-product formulation, as demonstrated in the following section.

The construction of the emission matrix $O$ requires a different notion of compatibility. While $M$ describes the relation between a parent latent representation and the composition of two candidate child representations, $O$ directly relates a latent state to an observable word. Since the initial latent vectors are constructed from the category centroids, the geometric proximity between the latent vectors and the word embeddings provides a natural basis for defining the emission probabilities. We therefore first compute the Euclidean distance
\begin{equation}
d_{ia}
=
\left\|
\mathbf{h}_i-\mathbf{w}_a
\right\|,
\end{equation}
where $\mathbf{h}_i$ denotes the vector representation of latent state $i$ and $\mathbf{w}_a$ denotes the embedding vector of observable word $a$.

For each latent state, the \(k\) nearest word embeddings are selected according to their Euclidean distance. Let \(\mathcal{B}_i\) denote the set of the \(k\) nearest word embeddings to latent state \(i\), and let \(d_{ia}\) denote the Euclidean distance between latent state \(i\) and word embedding \(a\). The emission probabilities are defined as
\begin{equation}
O_{ia}
=
\begin{cases}
\displaystyle
\frac{d_{ia}^{-\alpha}}
{\displaystyle\sum_{a\in\mathcal{B}_i} d_{ia}^{-\alpha}},
& a\in\mathcal{B}_i, \\[10pt]
0,
& a\notin\mathcal{B}_i,
\end{cases}
\label{eq:O}
\end{equation}
The parameters \(k\) and \(\alpha\) are chosen empirically to yield more stable model results. This inverse-distance weighting assigns larger emission probabilities to words that are closer to the corresponding latent vector, while the normalization ensures that \(\sum_a O_{ia}=1\) for each latent state.

As a concrete illustration of how the latent states are related to the vocabulary in the reduced embedding space, Table~\ref{tab:knn_noun} shows the \(k=15\) vocabulary vectors nearest to the noun-category centroid for a single random-projection realization of the 100-dimensional GloVe embeddings at accessible dimensions \(q=5\), \(15\), and \(100\). For each value of \(q\), the noun-category centroid is constructed from the projected and centered embeddings of the noun words, and the Euclidean distance from this centroid to every word embedding in the full vocabulary is computed. The \(15\) words with the smallest distances are then reported in order of increasing distance.

As shown in Table~\ref{tab:knn_noun}, the nearest neighbors of the noun-category centroid are not restricted to nouns, since the search is performed over the full vocabulary. Moreover, the composition and ordering of the nearest-neighbor set change with the accessible dimension \(q\). As \(q\) increases, the neighborhood of the noun-category centroid becomes dominated by noun embeddings, suggesting that the higher-dimensional representation better preserves the category-specific structure of the embedding space.

\begin{table}[t]

\centering

\caption{The $k=15$ nearest vocabulary words to the noun-category centroid at accessible dimensions $q=5$, $15$, and $100$. The grammatical category of each word is indicated in parentheses: N (noun), V (verb), Adj (adjective), Adv (adverb), and P (preposition).}

\label{tab:knn_noun}

\scriptsize

\setlength{\tabcolsep}{4pt}

\renewcommand{\arraystretch}{0.95}

\begin{tabular}{c l l l}
\hline
Rank & $q=5$ & $q=15$ & $q=100$ \\
\hline
1 & \mbox{tarry (V)} & \mbox{salving (V)} & \mbox{yuria (N)} \\
2 & \mbox{yuria (N)} & \mbox{multivalent (Adj)} & \mbox{geraniol (N)} \\
3 & \mbox{rab (N)} & \mbox{countersign (V)} & \mbox{tisiphone (N)} \\
4 & \mbox{peleus (N)} & \mbox{stingingly (Adj)} & \mbox{ramson (N)} \\
5 & \mbox{trenchantly (Adv)} & \mbox{jovita (N)} & \mbox{clearchus (N)} \\
6 & \mbox{concerned (Adj)} & \mbox{scansion (N)} & \mbox{wist (V)} \\
7 & \mbox{ephesian (Adj)} & \mbox{lowlander (N)} & \mbox{bailor (N)} \\
8 & \mbox{upwa (N)} & \mbox{akeley (N)} & \mbox{loadstar (N)} \\
9 & \mbox{chemosphere (N)} & \mbox{fluyt (N)} & \mbox{faline (N)} \\
10 & \mbox{nasally (Adv)} & \mbox{undogmatic (Adj)} & \mbox{rosily (Adv)} \\
11 & \mbox{unsent (Adj)} & \mbox{ad-libbing (V)} & \mbox{mathe (N)} \\
12 & \mbox{impair (V)} & \mbox{yuria (N)} & \mbox{sorata (N)} \\
13 & \mbox{submucosa (N)} & \mbox{insurrectionist (N)} & \mbox{spinneret (N)} \\
14 & \mbox{outwith (P)} & \mbox{tisiphone (N)} & \mbox{mandioca (N)} \\
15 & \mbox{swashbuckling (Adj)} & \mbox{vaunt (V)} & \mbox{abrading (V)} \\
\hline
\end{tabular}

\end{table}

Once $M$ and $O$ have been constructed, texts are sampled from the resulting grammar, and the corresponding model observables are measured as a function of the embedding dimension. In the following section, we first apply this procedure to synthetic data with a known planted effective dimension to evaluate whether the model observables can recover the imposed dimensional structure.

\section{Synthetic Data with a Planted Effective Dimension}
We consider a synthetic dataset with ambient dimension $D$ and a planted effective dimension $d$, providing a controlled setting in which the effective dimension is known a priori. The dataset is constructed such that only $d$ dimensions contain independent information, while the remaining $D-d$ dimensions are linear combinations of these independent dimensions and therefore contain no additional independent information.

We generate a vocabulary of $W$ vectors, where $W$ denotes the vocabulary size, and divide them among a predefined number of categories. Within each category, a reference vector is generated in the $d$-dimensional independent space. Specifically, its components are drawn independently from a standard Gaussian distribution and scaled by $1/\sqrt{d}$,
\begin{equation}
\mathbf{x}_c
=
\frac{1}{\sqrt{d}}\boldsymbol{\xi}_c,
\qquad
\boldsymbol{\xi}_c\sim\mathcal{N}(\mathbf{0},I_d),
\end{equation}
where $\mathbf{x}_c$ denotes the reference vector for category $c$.

The remaining vectors within category $c$ are generated by adding Gaussian perturbations to the reference vector,
\begin{equation}
\mathbf{x}
=
\mathbf{x}_c
+
\frac{\sigma}{\sqrt{d}}\boldsymbol{\eta},
\qquad
\boldsymbol{\eta}\sim\mathcal{N}(\mathbf{0},I_d),
\end{equation}
where $\sigma$ controls the spread of the vectors around their category reference vector. In the present calculations, we set $\sigma=1.2$. This construction produces groups of vectors that share a common category-dependent component while retaining variability among individual vectors.

The resulting $d$-dimensional vectors are then embedded into an ambient space of dimension $D$. The $d$ independent components are assigned to randomly selected coordinate positions, while each of the remaining $D-d$ coordinates is constructed as a random linear combination of the $d$ independent components. The coefficients defining these linear combinations are generated once and are then held fixed for all vocabulary vectors. Thus, all vectors are transformed by the same linear embedding.

For example, consider a three-dimensional vector $\mathbf{x}=(x_1,x_2,x_3)$ embedded into a seven-dimensional space. One possible representation is
\begin{equation}
\mathbf{x}^{(7)}
=
(y_1,x_1,y_3,x_2,y_5,y_6,x_3),
\end{equation}
where each dependent coordinate has the form
\begin{equation}
y_j
=
a_{1j}x_1+a_{2j}x_2+a_{3j}x_3.
\end{equation}
The coefficients $a_{1j}$, $a_{2j}$, and $a_{3j}$ are randomly generated but are fixed across all vocabulary vectors. Consequently, the seven-dimensional representation is obtained through a common linear transformation of the original three-dimensional vectors. Although the vectors are represented in a seven-dimensional ambient space, their variation remains confined to a three-dimensional linear subspace.

More generally, the construction can be written as
\begin{equation}
\mathbf{x}^{(D)}
=
\mathbf{x}^{(d)}A,
\end{equation}
where $A$ is a fixed $d\times D$ transformation matrix of rank $d$. The same matrix $A$ is applied to every vocabulary vector, ensuring that the resulting dataset has a planted effective dimension $d$ despite being represented in an ambient space of dimension $D$.

To examine how the model observables depend on embedding dimensionality, the ambient vectors are projected onto lower-dimensional subspaces of dimension $q$, with $q$ varied from $1$ to $D$. This dimensionality reduction is performed using random projection. For each RP realization, a random orthonormal basis is generated in the $D$-dimensional ambient space, and the first $q$ directions of this basis define the projection subspace. Each ambient vector $\mathbf{x}^{(D)}$ is then projected as
\begin{equation}
\mathbf{x}^{(q)}
=
\mathbf{x}^{(D)}Q_q,
\end{equation}
where $Q_q$ is a $D\times q$ matrix with orthonormal columns. By varying $q$ from $1$ to $D$, progressively more directions of the ambient space become accessible to the model. After projection, the vocabulary vectors are centered by subtracting their mean in the $q$-dimensional projected space.

For each reduced dimension, the latent vectors are constructed following the procedure described above. The category centroids in the projected space are used as initial seeds, and the remaining latent vectors are generated recursively through vector addition as in Eq.~(\ref{eq:h}) until the required number $H$ of latent states is obtained. To avoid duplicate latent representations, a newly generated vector is accepted only if its Euclidean distance from every previously generated latent vector exceeds a numerical tolerance of $10^{-10}$.

The generation process of a CFG is initiated from a designated start symbol, which defines the initial state from which the subsequent branching process develops. In the original RLM, the identity of this start symbol is kept fixed while the temperature-like control parameters are varied \cite{degiuli2019random}. Thus, our construction retains the sampling procedure of the original RLM, while replacing its ensemble of random grammatical weights with embedding-derived branching and emission probabilities. In our vector-based construction, each latent symbol is additionally associated with a geometric representation derived from the embedding space. Consequently, although the identity of the start symbol can be kept fixed, its associated latent vector may change as the accessible embedding dimension is varied, introducing an additional dependence on $D$ through the initial state of the latent branching process.

To avoid this additional dependence and maintain a common geometric reference for the start state across dimensions, we represent the start state by the zero vector. The zero vector provides a natural choice because its geometric properties remain invariant under changes in dimension: its norm is always zero and its dot product with every latent vector vanishes for any $D$. In contrast, assigning a fixed nonzero value to each component would generally introduce a dimension-dependent norm. After constructing the full set of latent vectors, we set the final latent state to the zero vector. In our notation, this corresponds to the \(H\)th latent vector, such that \(\mathbf{h}_{H}=\mathbf{0}\). This state is subsequently used as the start stat during sampling.

As discussed earlier, the reliability of RP can be improved by averaging over multiple independent projections. Therefore, for each fixed target dimension $q$, we keep the original synthetic dataset fixed and generate $m=100$ independent projection replicas. For each replica, the corresponding latent vectors and grammar matrices $M$ and $O$ are constructed, and the model observables are measured. The resulting observables are then averaged across replicas. We found that averaging the projected representations before constructing a single grammar produced less stable results; therefore, replica averaging is performed at the level of the measured observables rather than the projected representations.

The pair-selection procedure used to generate the latent vectors is kept identical across different projection dimensions and replicas. Specifically, the same sequence of pair indices is used in each case, while the vectors associated with these indices change according to the corresponding projected embedding space. This choice reduces additional variability arising from the latent-vector generation procedure, allowing differences across replicas to arise primarily from the random projections.

To construct the grammar matrices \(M\) and \(O\), we use Eqs.~(\ref{eq:M}) and~(\ref{eq:O}), respectively. Their construction involves three parameters, \(\beta\), \(k\), and \(\alpha\). The parameter \(\beta\) controls how strongly differences in the compatibility scores affect the branching probabilities, \(k\) determines the number of vectors included in \(\mathcal{B}_i\), and \(\alpha\) controls how strongly their distances affect the emission probabilities. We examine different values of these parameters to identify a regime in which the measured observables exhibit stable behavior. For the artificial data analysis, we use \(\beta=1\), \(k=10\), and \(\alpha=0.5\).

\begin{figure}[t]

   \centering

   \includegraphics[width=1.0\columnwidth]{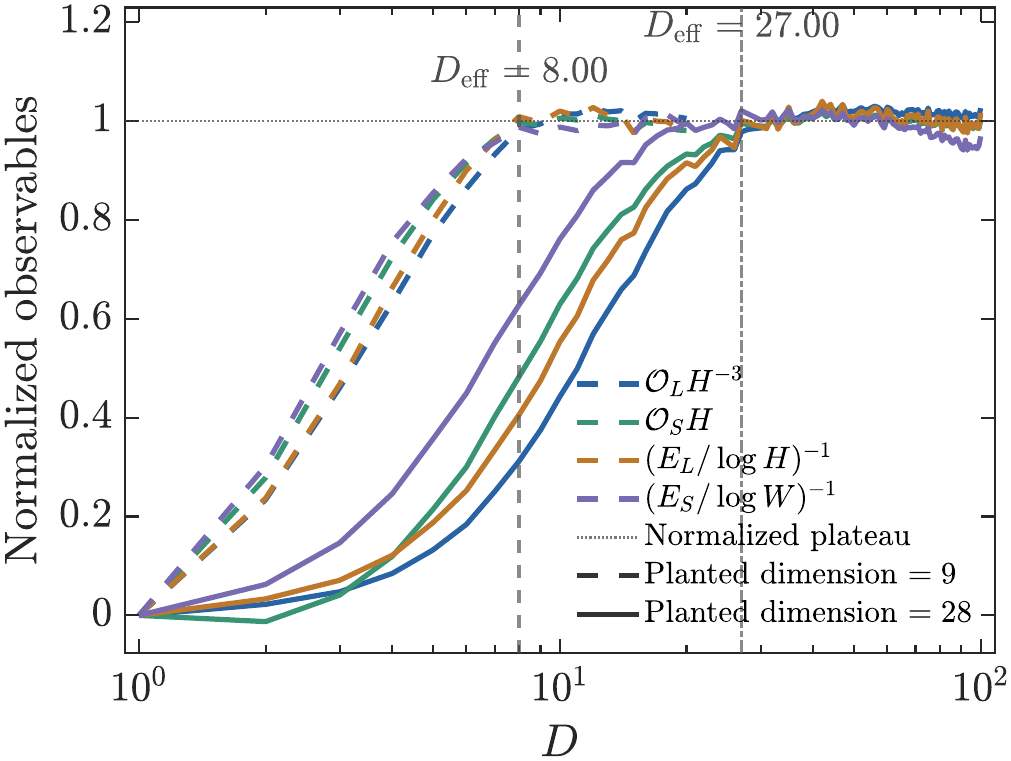}

   \caption{The model observables as a function of dimension \(D\) for synthetic datasets with planted effective dimensions \(d=9\) (dashed curves) and \(d=28\) (solid curves). The four observables, \(\mathcal{O}_{L}H^{-3}\), \(\mathcal{O}_{S}H\), \((E_L/\log H)^{-1}\), and \((E_S/\log W)^{-1}\), are normalized relative to their fitted plateau values and approach the normalized plateau value of \(1\) as \(D\) increases. The vertical dashed lines indicate the estimated effective dimensions \(D_{\mathrm{eff}}\), defined as the smallest sampled dimensions for which all four normalized observables are simultaneously within \(4\%\) of their respective fitted plateaus. The results are obtained using four categories, \(W=1000\) embedding words, \(H=25\) latent vectors, \(k=10\), \(\alpha=0.5\), \(\beta=1\), \(400\) random-projection replicas, and \(100\) sampled sentences per grammar realization.}

   \label{null}

\end{figure}

Once $M$ and $O$ are defined, sampling is performed by fixing a latent state as the root of the CFG and recursively sampling both the latent and surface structures of the grammar \cite{degiuli2019random}. From the sampled texts, we calculate the entropy and order parameters introduced above as the measured observables of the model. Their behavior as a function of dimension is shown in Fig.~\ref{null}.

We consider two synthetic datasets with planted effective dimensions $d=9$ and $d=28$, using four vocabulary categories, $H=25$ latent vectors, and a vocabulary size of $W=1000$. For each grammar realization, we sample 100 sentences and examine whether the proposed framework recovers the planted dimensions. Figure~\ref{null} shows the four measured observables: $\mathcal{O}_{L}H^{-3}$, the order parameter associated with the latent structure of the grammar; $\mathcal{O}_{S}H$, the order parameter associated with the surface structure; $(E_L/\log H)^{-1}$, the inverse normalized entropy of the latent structure; and $(E_S/\log W)^{-1}$, the inverse normalized entropy of the surface structure.

Before estimating the effective dimension, the four measured observables are standardized because they have different numerical scales. For each observable \(X_i(D)\), with \(i=1,\ldots,4\), we define

\begin{equation}
Z_i(D)
=
\frac{X_i(D)-\overline{X_i}}{\sigma_i},
\label{eq:standardization}
\end{equation}
where \(\overline{X_i}\) and \(\sigma_i\) denote the mean and standard deviation of the \(i\)th observable over the dimensions considered. This transformation shifts each observable to zero mean and rescales it to unit standard deviation, allowing the four observables to contribute on comparable scales to the joint fit.

To characterize the transition from dimension-dependent behavior to saturation, we use a shared segmented regression, detailed in Appendix~\ref{app:effective_dimension}.

As shown in Fig.~\ref{null}, the proposed framework produces effective-dimension estimates close to the planted dimensions of the synthetic datasets. For the dataset with planted dimension \(d=9\), the estimated effective dimension is \(D_{\mathrm{eff}}=8\), while for the dataset with \(d=28\), the method yields \(D_{\mathrm{eff}}=27\). Thus, in both cases, the estimated effective dimension differs from the planted value by only one dimension. This small discrepancy may be attributed to fluctuations and noise in the measured observables, particularly at higher dimensions, which can affect the point at which all four observables simultaneously satisfy the convergence criterion. Overall, these results demonstrate that our proposed approach can identify the underlying effective dimension of the synthetic embedding space with good accuracy despite fluctuations in the observables.

In the following section, we apply the same framework to the GloVe embeddings to obtain an estimate of their effective dimension.

\section{GloVe Word Embeddings}

Having validated the framework on synthetic datasets with planted effective dimensions, we next apply the same procedure to real word embeddings. We use the pretrained GloVe 6B word embeddings \cite{pennington2014glove}, trained on Wikipedia 2014 and Gigaword 5, with a corpus of 6 billion tokens and a vocabulary of 400,000 words. The embeddings are available in dimensions $50$, $100$, $200$, and $300$.

For the present analysis, we select a vocabulary of $2000$ words and use the Moby Part-of-Speech (MobyPOS) lexicon \cite{ward2002moby}. From the available MobyPOS categories, we use seven grammatical categories for the present analysis. The centroid of each category is used as an initial latent-vector seed, resulting in seven initial seeds. We set the total number of latent vectors to $H=50$; therefore, the remaining latent vectors are generated recursively using the same procedure described for the synthetic datasets in the previous section.

\begin{figure*}[t]
\centering

\setlength{\abovecaptionskip}{2pt}
\setlength{\belowcaptionskip}{0pt}

\begin{minipage}{0.80\textwidth}
\centering

% First row
\begin{minipage}[t]{0.48\linewidth}
    \centering
    \includegraphics[width=\linewidth]{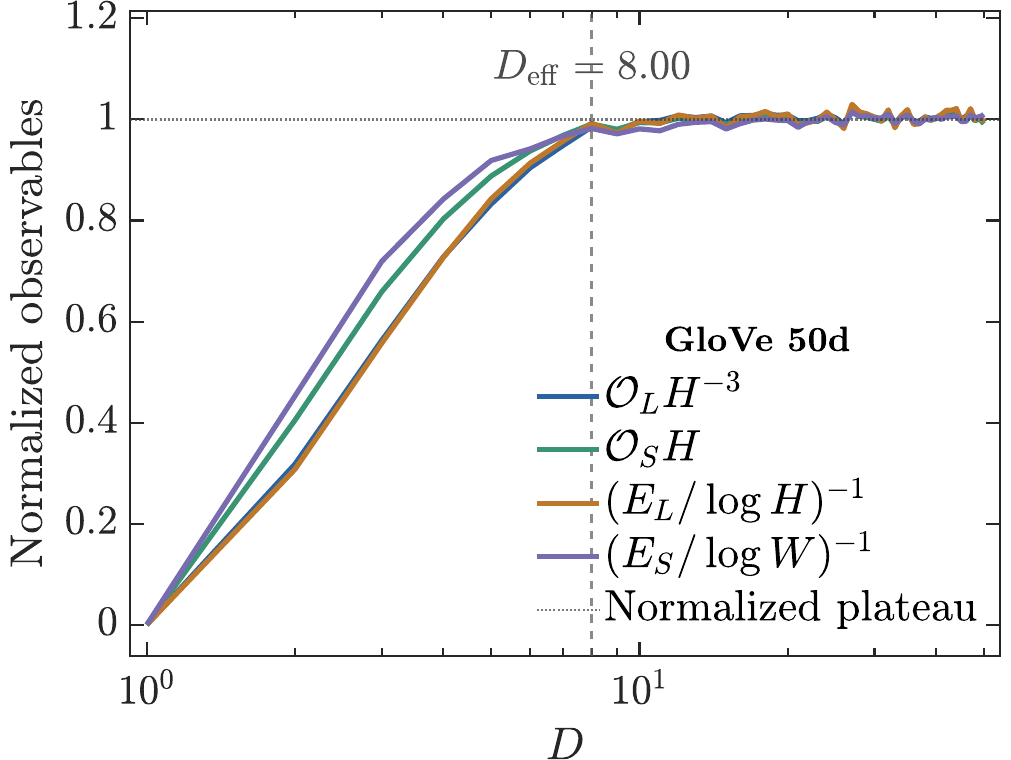}
\end{minipage}\hfill
\begin{minipage}[t]{0.48\linewidth}
    \centering
    \includegraphics[width=\linewidth]{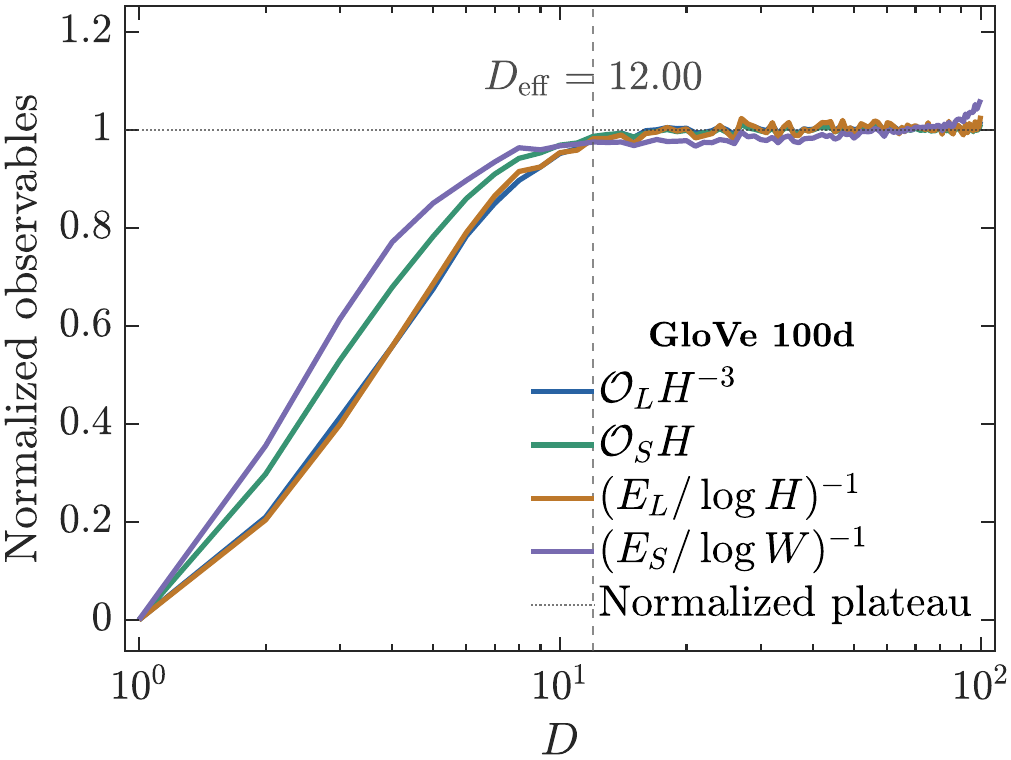}
\end{minipage}

\vspace{2pt}

% Second row
\begin{minipage}[t]{0.48\linewidth}
    \centering
    \includegraphics[width=\linewidth]{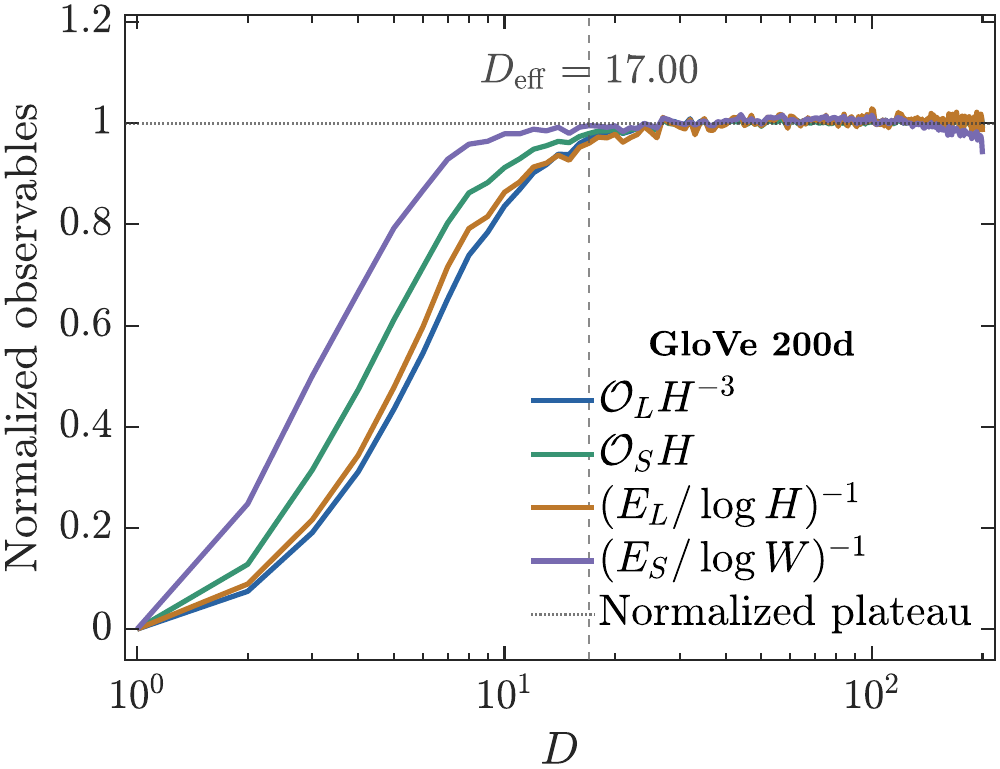}
\end{minipage}\hfill
\begin{minipage}[t]{0.48\linewidth}
    \centering
    \includegraphics[width=\linewidth]{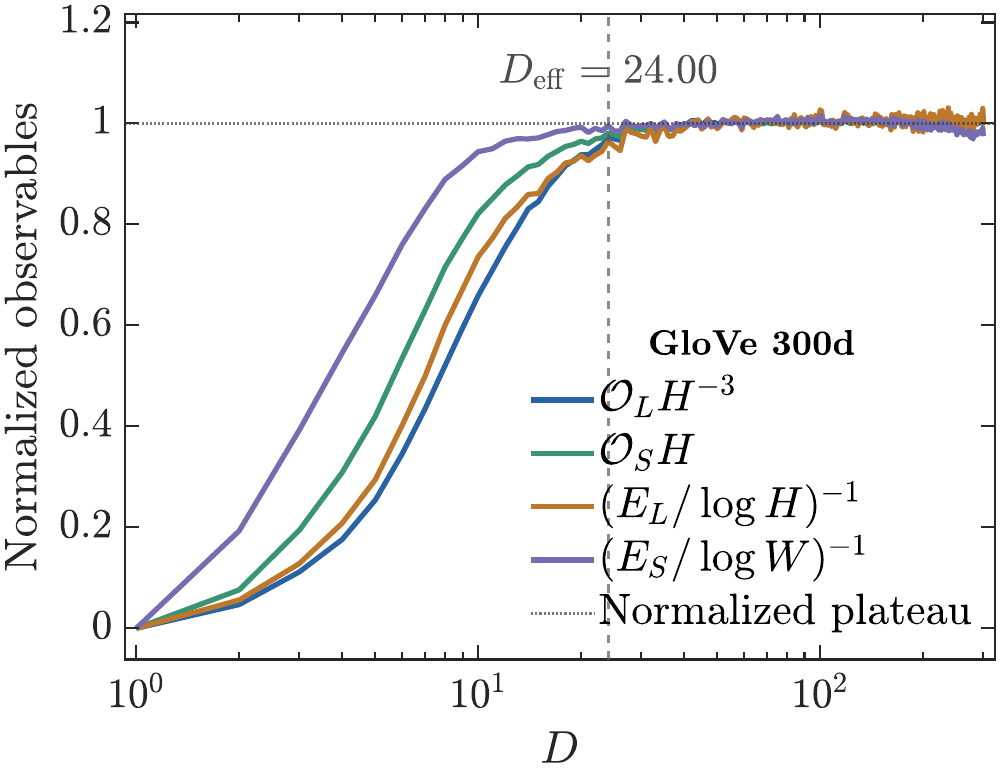}
\end{minipage}

\end{minipage}

\caption{Results for GloVe word embeddings with dimensions 50, 100, 200, and 300. The effective dimension $D_{\mathrm{eff}}$ is defined as the smallest sampled dimension for which all four normalized model observables are simultaneously within 4\% of their fitted plateau values. The results are obtained using seven categories, $W=2000$ embedding words, $H=50$ latent vectors, $k=10$, $\alpha=0.5$, 400 random-projection replicas, and 100 sampled sentences per grammar realization.}

\label{fig:glove_results}
\end{figure*}

For each embedding dimension, the latent vectors and word-embedding vectors are used to construct the grammar matrices $M$ and $O$. The CFG is then sampled to generate the latent and surface structures, from which the corresponding entropy and order parameters are measured. The same procedure introduced in the previous section is subsequently applied to these observables to estimate the effective dimension of the GloVe embeddings. The results for the $50$-, $100$-, $200$-, and $300$-dimensional GloVe spaces are shown in Fig.~\ref{fig:glove_results}.

For the 50-, 100-, 200-, and 300-dimensional GloVe embeddings, we obtain effective dimensions of \(D_{\mathrm{eff}}=8\), \(12\), \(17\), and \(24\), respectively. In all cases, the estimated effective dimension is substantially smaller than the full dimensionality of the corresponding GloVe embedding space. Moreover, although \(D_{\mathrm{eff}}\) increases with the original embedding dimension, it does so much more slowly than the full dimensionality. The results were obtained using seven categories, \(W=2000\) embedding words, \(H=50\) latent vectors, \(\beta=1\), \(k=10\), \(\alpha=0.5\), \(400\) random-projection replicas, and \(100\) sampled sentences. Interestingly, our estimated effective dimension of 24 for the 300-dimensional GloVe embeddings is in close agreement with the global intrinsic dimension of 24.77 obtained using an independent approach \cite{kataiwa2025measuring}. In this approach, the local intrinsic dimensionality is estimated using the five nearest neighbors of each embedding vector. The global estimate is then obtained by taking the harmonic mean of the local intrinsic dimensionality estimates across all embedding vectors \cite{mackay2005comments}.

\begin{figure}[!t]
    \centering
    \includegraphics[
        width=0.5\textwidth
    ]{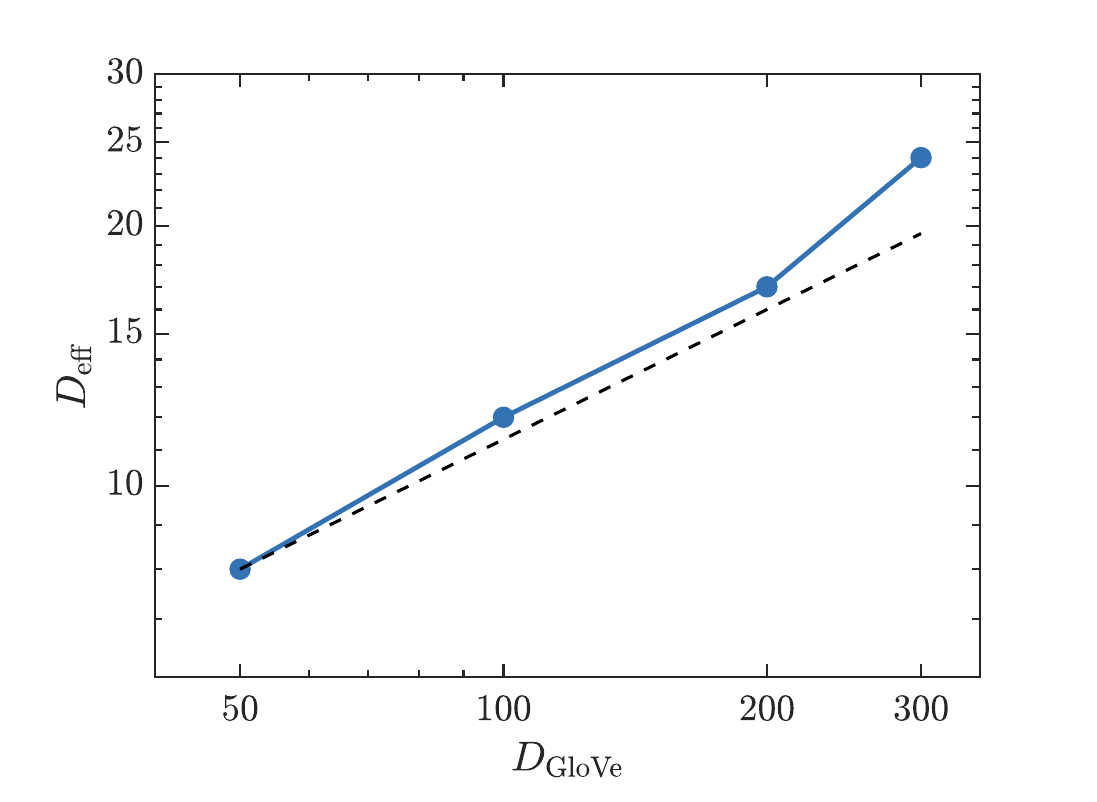}
    \vspace{-0.2cm}
    \caption{Effective dimension ($D_{\mathrm{eff}}$) as a function of the ambient GloVe embedding dimension ($D_{\mathrm{GloVe}}$), shown on a log--log scale. The dashed line represents the square-root scaling $D_{\mathrm{eff}}\propto D_{\mathrm{GloVe}}^{1/2}$.}
    \label{fig:effective_dimension_ratio}
\end{figure}

To further examine how the effective dimension depends on the ambient GloVe dimension, we plot \(D_{\mathrm{eff}}\) as a function of \(D_{\mathrm{GloVe}}\) on a log--log scale, as shown in Fig.~\ref{fig:effective_dimension_ratio}. The results show that the effective dimension increases with the ambient embedding dimension, with a trend close to \(D_{\mathrm{eff}}\propto D_{\mathrm{GloVe}}^{1/2}\). Although the available GloVe dimensions cover a limited range, this observation suggests that the effective dimension increases more slowly than the ambient embedding dimension.

\begin{figure*}[!t]
\centering

\setlength{\abovecaptionskip}{2pt}
\setlength{\belowcaptionskip}{0pt}

\begin{minipage}{0.80\textwidth}
\centering

% First row
\begin{minipage}[t]{0.48\linewidth}
    \centering
    \includegraphics[width=\linewidth]{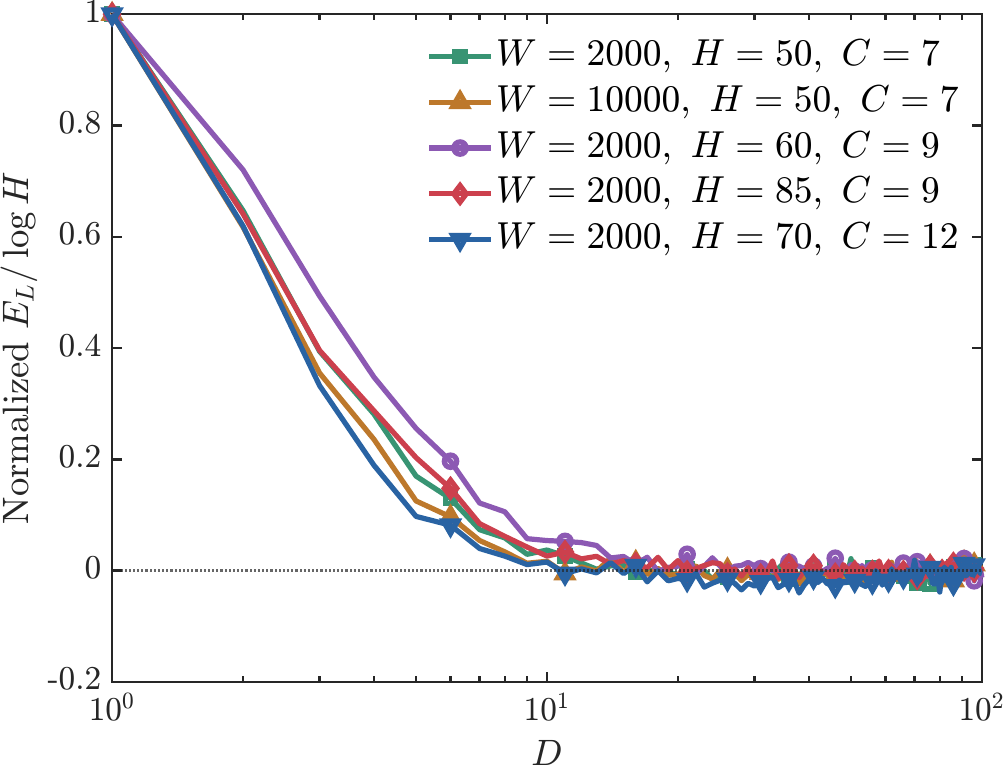}
\end{minipage}\hfill
\begin{minipage}[t]{0.48\linewidth}
    \centering
    \includegraphics[width=\linewidth]{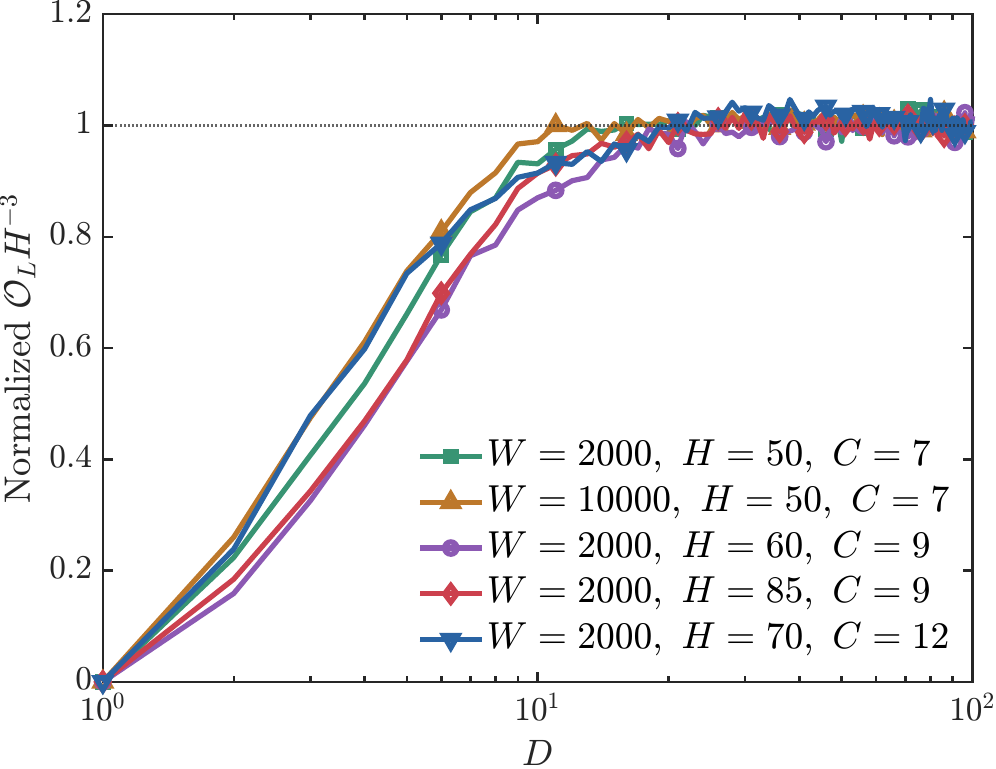}
\end{minipage}

\vspace{2pt}

% Second row
\begin{minipage}[t]{0.48\linewidth}
    \centering
    \includegraphics[width=\linewidth]{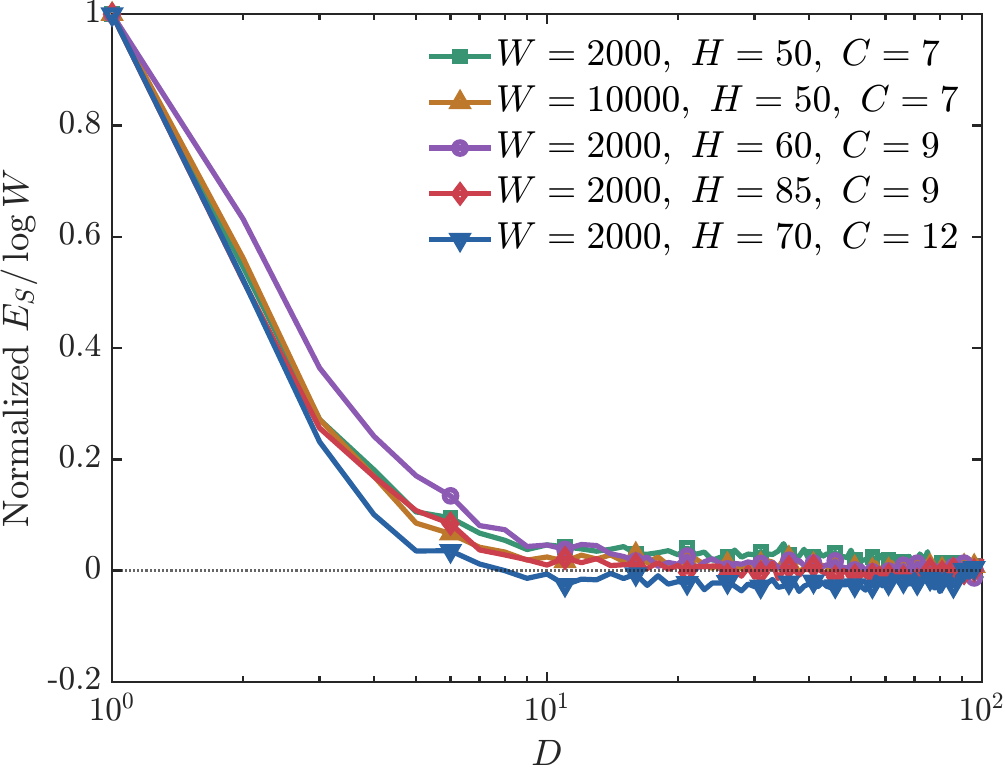}
\end{minipage}\hfill
\begin{minipage}[t]{0.48\linewidth}
    \centering
    \includegraphics[width=\linewidth]{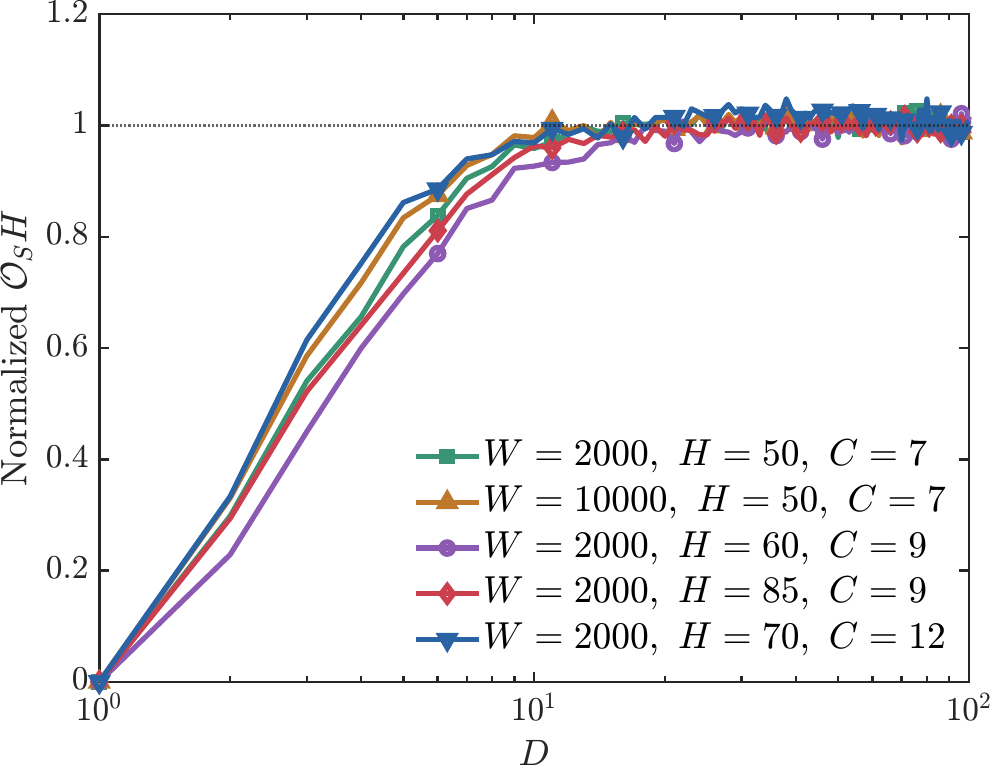}
\end{minipage}

\end{minipage}

\caption{Results for GloVe 100D, obtained using several sets of model parameters and four model observables. The location of the effective dimension is robust to variations in the model parameters. The results are obtained using $k=10$, $\alpha=0.5$, 100 random-projection replicas, and 100 sampled sentences per grammar realization.}

\label{fig:all}
\end{figure*}

To examine the dependence of the results on the model parameters, we vary the vocabulary size \(W\), the number of latent states \(H\), and the number of vocabulary categories \(C\). As shown in Fig.~\ref{fig:all}, increasing the vocabulary size from \(W=2000\) to \(W=10,000\) does not change the behavior of the model observables or the onset of saturation. In contrast, \(C\) and \(H\) cannot be varied independently over an arbitrary range while maintaining stable large-dimensional behavior. For a fixed \(H\), increasing \(C\) can cause the observables to no longer approach stable finite values, while increasing \(H\) for a fixed \(C\) does not necessarily restore saturation. This indicates that the stability of the model depends on the relation between \(C\) and \(H\), rather than on either parameter independently. Since increasing \(C\) also increases the number of category centroids used as initial latent seeds, we vary \(H\) together with \(C\) to identify combinations for which the model reaches a stable large-dimensional regime. As shown in Fig.~\ref{fig:all}, increasing the number of categories from \(C=7\) to \(C=9\) and \(C=12\) requires a corresponding increase in the number of latent vectors from \(H=50\) to \(H=60\) and \(H=70\), respectively, to obtain stable finite observables at higher dimensions. However, for a fixed value of \(C\), \(H\) cannot be chosen arbitrarily. If the number of latent vectors is either too small or too large relative to \(C\), the observables may fail to approach stable finite values at higher dimensions. The same behavior is observed for synthetic data with a planted effective dimension, where appropriate choices of \(C\) and \(H\) are likewise required for the observables to approach stable finite values at large dimensions. Therefore, \(C\) and \(H\) must be adjusted jointly to obtain stable behavior of the model observables.

\section{Discussion and Conclusion}

We have shown that an RLM-inspired framework provides a convenient approach for detecting the effective dimension of high-dimensional embedding vectors. In our approach, the grammar weights are determined by the geometric relationships between embedding vectors rather than randomly drawn from a statistical ensemble, as in the original RLM. We use the four RLM-inspired observables to identify the transition from dimension-dependent behavior to saturation, rather than the original RLM transition between disordered and organized regimes. After validating the approach on a synthetic dataset with a planted effective dimension, we applied it to pretrained GloVe embeddings and estimate their effective dimension. Our results indicate that GloVe embedding vectors are highly redundant, with most of the informative structure contained in a substantially lower-dimensional space.

The embedding-based PCFG framework inspired by the RLM developed here therefore provides a route for investigating how the geometry of continuous language representations is related to the statistical structure of a generative grammar. This framework could be extended beyond static word embeddings to representations learned by modern language models, providing a way to investigate which geometric properties of these representations are relevant to the emergence of statistical structure in language.

\begin{acknowledgments}
EDG acknowledges NSERC Discovery Grant RGPIN-2020-04762. Open AI ChatGPT (GPT-5.6 Sol) was used in the preparation of this manuscript.
\end{acknowledgments}

\appendix

\section{Estimation of the Effective Dimension}
\label{app:effective_dimension}

The effective dimension is estimated using a shared segmented regression
to characterize the transition from dimension-dependent behavior to
saturation in the four model observables.

At lower dimensions, where the observables vary with dimension, their dependence is approximated by a linear function of \(\log_{10}D\). At higher dimensions, their behavior is approximated by a constant plateau. Accordingly, each standardized observable is fitted as

\begin{equation}
\widehat{Z}_i(D)
=
\begin{cases}
a_i+b_i\left[\log_{10}(D)-\log_{10}(D_c)\right],
& D<D_c,\\[4pt]
a_i,
& D\geq D_c,
\end{cases}
\label{eq:piecewise}
\end{equation}
where \(a_i\) represents the fitted plateau value, \(b_i\) describes the dimension-dependent trend below the plateau, and \(D_c\) is a common breakpoint shared by all four observables. The parameters \(a_i\) and \(b_i\) are fitted independently for each observable, whereas \(D_c\) is determined jointly.

For a candidate breakpoint \(D_c\), the fitting error is quantified by the total sum of squared residuals,

\begin{equation}
\mathrm{SSE}(D_c)
=
\sum_i\sum_D
\left[
Z_i(D)-\widehat{Z}_i(D)
\right]^2.
\label{eq:SSE}
\end{equation}

A soft support penalty is added to the fitting criterion to discourage breakpoint locations for which only a small number of sampled dimensions lie on either side of the breakpoint. The breakpoint \(D_c\) is selected by minimizing the resulting penalized objective. Standardization is used only for this joint breakpoint estimation, preventing observables with larger numerical scales from contributing disproportionately to the fit.

After determining \(D_c\), the same segmented model is fitted to the raw, unstandardized observables with the breakpoint held fixed. This provides a fitted plateau value \(P_i\) for each observable. Each raw observable is then normalized relative to its initial value and fitted plateau according to

\begin{equation}
\widetilde{X}_i(D)
=
\frac{X_i(D)-X_i(D_{\min})}
{P_i-X_i(D_{\min})},
\label{eq:plateau_normalization}
\end{equation}
where \(D_{\min}\) is the smallest sampled dimension. Under this normalization, the initial value is mapped to zero and the fitted plateau is mapped to one, allowing the convergence of all four observables to be assessed on a common scale.

The effective dimension is then defined as the smallest sampled dimension for which all four normalized observables are simultaneously within a prescribed tolerance \(\epsilon\) of their fitted plateau,

\begin{equation}
D_{\mathrm{eff}}
=
\min
\left\{
D:
\left|\widetilde{X}_i(D)-1\right|
\leq \epsilon
\quad
\text{for all } i=1,\ldots,4
\right\}.
\label{eq:effective_dimension}
\end{equation}

Thus, \(D_c\) serves as an intermediate breakpoint used to estimate the plateau values of the four observables, whereas \(D_{\mathrm{eff}}\) is the final estimate of the effective dimension based on their simultaneous convergence. In the present analysis, the convergence tolerance is set to \(\epsilon=0.04\), corresponding to the interval \(0.96\leq\widetilde{X}_i(D)\leq1.04\). 

\bibliography{references}

\end{document}